# Glass Inside the Patch: Explaining and Reducing False Alarms of a Diffusion-Based Artifact Detector on Prostate Biopsies

Konstantinos Moutselos and Ilias Maglogiannis, *Senior Member, IEEE*

***Abstract*—**One-class artifact detectors for whole-slide images learn from clean tissue, but they flag normal tissue that looks unfamiliar. We study why a diffusion-based detector trained on resection sections raises false alarms on prostate biopsies, and how to reduce them. Most of each biopsy patch is glass. Analyses of resection sections, synthetic inputs, and two biopsy sets show that glass inside the patch raises the reconstruction error of all its tissue. The effect arises mainly in the variational autoencoder that encodes the patch. The encoder also raises the error at the patch border. Three scoring changes need no retraining. They encode each patch with surrounding context, average shifted grids over patches with the least glass, and score a distance from clean reference tissue conditioned on glass share. Together they raised artifact Dice from 0.216 to 0.258 (difference 0.042, 95% CI 0.003 to 0.086) on 28 blind multicenter sections. Retraining on clean sections mixed with biopsies raised the partial area under the curve on a uropathologist-annotated core needle biopsy set from 0.172 to 0.227 (difference 0.055, 95% CI 0.031 to 0.077), with no loss shown on sections. The cost was a tumor flag rate higher by up to 0.023. The distance score helped on PANDA biopsies but not on the core needle biopsy set. No option found the most artifact and flagged the least tumor. Biopsy artifact detectors should therefore limit the glass in each scored patch, validate their score at each site against pathologists' labels, and report the tumor they flag.

***Index Terms*—** Artifact detection, computational pathology, diffusion models, prostate biopsy, quality control, whole-slide imaging.

## I. INTRODUCTION

Whole-slide images carry artifacts from slide preparation and scanning, such as tissue folds, out-of-focus regions, air bubbles, and pen marks. They distort what a pathologist or an algorithm reads from the slide. A quality-control step that finds them is therefore part of most digital pathology pipelines, but current tools need either tuned thresholds or pixel annotations [1], [2]. Rule-based tools need thresholds tuned to each laboratory. Supervised detectors need pixel annotations of each artifact type and may miss a type they were never shown.

One-class detectors learn what clean tissue looks like and flag what they cannot reproduce, so they need few or no artifact labels. A recent detector of this kind adapts PixCell, a latent diffusion model for histopathology [3], to clean patches. It scores each region by how poorly the model predicts the noise added to it, which we call its reconstruction error [4]. We studied how such a detector should be evaluated [5] and examined its training recipe [6]. The weakness of the approach is its false alarms. A one-class detector flags anything unfamiliar, and normal tissue that differs from the training patches is unfamiliar too. Each false alarm removes tissue from later analysis. When the tissue removed is tumor, the error reaches the diagnosis.

Prostate core needle biopsies make this problem acute. A core is a thin strip of tissue, so most of a 1,024-pixel patch around it is glass, the empty slide around the tissue. Resection sections, on which such detectors are trained and tested, fill most of each patch with tissue. A detector trained on sections therefore meets biopsies with an input it has rarely seen. One could suspect that the training patches simply lacked tissue next to glass. We found that they did not.

This paper asks four questions about one diffusion-based detector, trained on clean patches of resection sections. Why does it raise false alarms on biopsies? Can changes in how the trained detector scores a slide reduce them, without retraining? Does a clean training pool that includes biopsy patches reduce them? Does the best way to score a slide depend on the tissue, and what does each choice cost in flagged tumor?

We answer the first question with controlled experiments on development sections and synthetic inputs, and with comparisons within the same grid cell on both biopsy sets. They show that the glass inside each input patch raises the reconstruction error of all the tissue in it. The effect arises mainly in the variational autoencoder (VAE) that encodes the

Manuscript received [date populated by IEEE]. This work was co-financed by the European Union and national funds through the National Strategic Reference Framework (NSRF) 2021–2027, under the Operational Programme "Competitiveness", Action "Bilateral Scientific and Technological Cooperation Greece–China" (Call Code 12KE, State Aid Code 11434), within the project "Research of Digital Pathology Image-based Intelligence Diagnosis Techniques of Prostate Cancer and Development of DT Software System - PRODIGY" (Grant Code: ΔΣΕΚΡ01-0021403, ERDF / European Regional Development Fund). The funder had no role in study design, data collection, analysis and interpretation, writing of the report, or the decision to submit. (Corresponding author: Konstantinos Moutselos.)

The authors are with the Department of Digital Systems, University of Piraeus, 80 Karaoli and Dimitriou Street, 18534 Piraeus, Greece (e-mail: kmouts@unipi.gr; imaglo@unipi.gr). ORCID: K. Moutselos 0000-0002-6759-8540; I. Maglogiannis 0000-0003-2860-399X.

patch. The same VAE also raises the error at the patch border.

Two changes follow from this mechanism and need no retraining. One encodes each patch with a frame of surrounding context. The other scores each slide with the patch grid shifted four ways and keeps, for each region, the patches that contain the least glass. A third change replaces the reconstruction error with a distance from clean reference tissue that is conditioned on the glass share of the patch, the share of it outside the tissue mask. We test these changes on the development sections and blind on SlideGuard [7], a multicenter benchmark whose labels are held by its organizers. We then train the same detector on two further clean pools, one of biopsies alone and one that mixes sections and biopsies. We test them on a core needle biopsy set annotated by uropathologists [8] and on a subset of PANDA [9]. For every biopsy map we report how often it flags tumor, which we treat as a safety cost of quality control.

The study makes four contributions. First, it explains a large part of the false alarms of a latent-diffusion artifact detector on patches that are mostly glass and locates their main source in the VAE. Every detector built on a latent diffusion model encodes its input with a similar VAE. Second, it shows that three scoring changes combined, with no retraining, improve artifact detection on sections from centers the detector has never seen, although no part tested on its own was shown to help there. Third, it shows that a clean pool mixing sections and biopsies improves detection on both biopsy sets with no loss shown on the development sections. Its cost is a small rise in flagged tumor, above our safety cost on one set in one of the two training seeds. A pool of biopsies alone instead improved detection on biopsies and lost it on sections. Fourth, it shows that the glass-conditioned distance score helped on one biopsy set but not on the other. The two sets differ in site and in who labeled them, pathologists or a supervised detector. The choices also differ in tumor flag rate, which a detection measure alone does not show. The study does not compare detectors. It uses one detector family throughout, so that each change can be traced to its cause.

Section II describes the data, the detector, and the measures (Fig. 1). Section III reports the results in the order of the four questions. Section IV discusses what they mean for quality control of biopsies and where they stop.

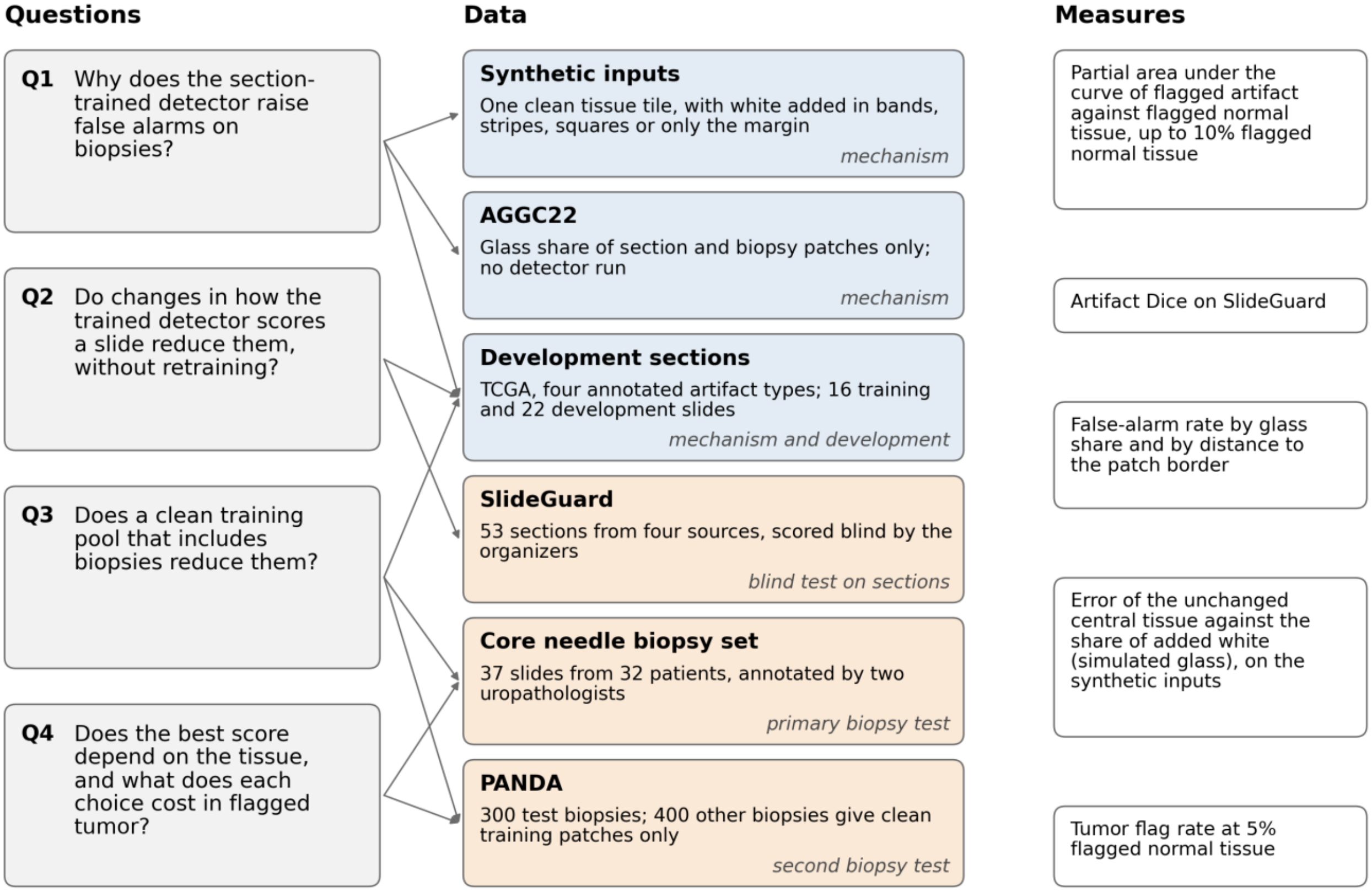

Fig. 1. Study overview. The questions (left) are answered on the data sets in the middle with the measures on the right. The development sections, the synthetic inputs, and AGGC22 are used to find where the false alarms come from. SlideGuard and the two biopsy sets are used to test the changes, and the PANDA training slides contribute only clean training patches.

## II. MATERIALS AND METHODS

### *A. Data*

The training and development slides are 40 diagnostic slides from The Cancer Genome Atlas (TCGA). They carry the public pixel annotations of AIRAQc [10] for out-of-focus regions, tissue folds, air bubbles, and pen marks. Sixteen slides were used for training and the remaining slides for development, following the split of our earlier study [5]. Of the 24 development slides, 22 were analyzed here, 9 clean and 13 with artifacts. The two left out were scanned at 20×, and their maps lie on a grid twice as coarse as the others. Neither carries artifact annotations, so leaving them out removed no annotated tissue. The training and development slides were used repeatedly during the study, so every result on them is descriptive.

SlideGuard [7] is a public benchmark of 53 H&E slides whose annotations are held by its organizers. It contains 25 TCGA slides and 28 slides from three other sources. These are 10 lung adenocarcinoma slides from Dartmouth-Hitchcock Medical Center, 6 lymphatic tissue slides from the Maria Skłodowska-Curie National Research Institute of Oncology, and 12 mouse skin slides. The Dartmouth slides belong to the Dartmouth Lung Cancer Histology Dataset [11]. Predictions were submitted as binary masks to the organizers' server, which returned per-slide scores. The 28 non-TCGA slides form the primary SlideGuard set, because they share no source with the training slides. SlideGuard contains sections only. The Dartmouth slides were obtained under that dataset's research-use agreement. Its owner approved in writing the upload of prediction masks and the reporting of scores, and confirmed this approval for the present study. No image of these slides is shown.

The core needle biopsy set [8] holds 37 H&E slides of 60 prostate cores from 32 patients. They were scanned on two scanners (Pannoramic 250 and 1000). Two uropathologists annotated 29 tissue classes by consensus, including an artifact class. Artifact pixels were taken as positives, tumor classes as tumor, two contamination classes were excluded, and all other tissue was taken as normal. Twenty slides contain artifact, which covers 2.1 million of 256 million scored pixels at the analysis resolution. The section-trained detector had been run on these slides earlier in the study, and 27 of them had been used in other work of ours. The two detectors trained with biopsy patches (Section II-D), however, were scored on them only once.

Two further sources served only the analysis of the mechanism. We used the AGGC22 challenge data [12] only to measure the glass share of 1,024-pixel patches from prostatectomy sections and from prostate biopsies. For the synthetic inputs, white standing in for glass was painted around fixed central tissue, so that any change in the error of that tissue came from the white alone (Supplementary Methods S1).

The PANDA challenge data [9] provided 300 prostate biopsies for testing, the PANDA test subset, 150 from Radboud University Medical Center and 150 from Karolinska Institutet. They carry no pixel artifact labels. Positives were taken from the artifact classes of GrandQC [2], a supervised artifact detector, run on each biopsy. This set therefore measures agreement with a supervised detector rather than with pathologists. Tumor was taken from the PANDA masks. A further 400 PANDA biopsies, disjoint by image identifier from the test images, were used only to build clean training pools (Section II-D). PANDA has no patient identifier, so a patient may contribute biopsies to both. Only public, de-identified datasets were used, each under its license or research-use agreement, and no new human data were collected.

## *B. Detector and slide scoring*

The detector is a latent diffusion transformer, PixCell-1024 [3], adapted with low-rank adapters [13] on clean patches of $1,024 \times 1,024$ pixels read at 10× (at about 5× on two slides, Supplementary Methods S2). The adapters sit on the query, key, value, and output projections of its self- and cross-attention layers. The clean training pool, which we call the section pool, holds 2,969 patches from the 16 training slides, selected by an entropy tissue mask [14] and visual exclusion of patches with marker ink. We call the detector trained on it the section-trained detector. In the denoising term of training, the conditioning input is replaced by a Gaussian draw from the statistics of embeddings of the UNI2-h pathology encoder [15], [6]. An anchor term lowers the error of clean patches at timestep labels, the diffusion step given to the transformer, near the one used at scoring ($t = 800$, below). A hinge term raises the error at annotated artifact positions of the training slides. Both terms use PixCell's null embedding, the fixed conditioning input that stands for no condition, as at scoring. The detector therefore used artifact annotations in training, but none at scoring. Supplementary Methods S2 gives the full recipe. Two training seeds, 42 and 7, were used for every detector in this study, to show how much results vary with the seed.

To score a slide, the frozen VAE of PixCell encodes each patch into a 16-channel latent of $128 \times 128$ positions. One sample of this latent is drawn. The latent is noised with one random draw of noise and passed to the transformer with the null embedding. The transformer receives the timestep label $t = 800$ together with a latent noised to the level of diffusion step 199. The two differ because the default scheduler of PixCell, through which we added the noise, orders its noise levels in reverse of the label, so that a label $t$ receives the noise of step $999 - t$. Training used the same convention, so the detector is scored with the pairing it was trained with. It was the only pairing that detected artifacts well (Supplementary Methods S2 and Table S1). A grid cell is one latent position, or $8 \times 8$ pixels at 10×. Its score is the squared difference between the predicted and the added noise, averaged over the 16 channels, and grid cells covered by several patches take the mean. We call this the reconstruction-error score. The scores of all grid cells of a slide form its map, which is smoothed with a Gaussian of $\sigma = 2$ grid cells and restricted to tissue: to the Otsu tissue mask on the sections and to the entropy tissue mask on the biopsies. The Otsu tissue mask marks pixels of the slide thumbnail whose saturation is above, or whose brightness is below, an Otsu threshold.

## *C. Changes that need no retraining*

Grid cells at the patch border have a higher error, mostly because the VAE sees no pixels beyond the patch (Section III-A). The context margin therefore encodes each patch together with a 128-pixel frame of the surrounding slide, so that the VAE sees $1,280 \times 1,280$ pixels. The central 1,024 pixels are the plain read of the patch. The latent is cropped back to its central $128 \times 128$ positions, so the transformer sees exactly the same region as before. Where the frame falls outside the slide it is filled with white. The margin costs about 1.56 times the VAE computation and leaves the transformer cost unchanged.

Glass inside a patch raises the error of all its tissue (Section III-A), so we score each grid cell from the patches that hold the least glass. Each slide is scored four times, with the patch grid shifted by (0, 0), (512, 0), (0, 512), and (512, 512) pixels, and we call each shifted grid a placement. Each grid cell is then covered by four patches that hold different amounts of glass. For each grid cell we compute the glass share g of every covering patch. It is the share of the patch outside the Otsu tissue mask, on every set, after holes enclosed by tissue are filled on the whole slide's mask. White enclosed by tissue, such as the lumens of fat cells, therefore counts as tissue. White connected to the empty slide around the tissue counts as glass, and so do fat lumens that open onto it at the tissue edge. We keep the placements whose g is at most 0.05 above the smallest and average their scores. We call this low-glass placement averaging. The single-placement map uses the unshifted grid only. All maps of the two detectors trained with biopsy patches, and of the detectors they are compared with, were made with the context margin and low-glass placement averaging.

The third change replaces the score itself. The reconstruction-error score keeps only the size of the residual, while the glass-conditioned distance score also uses what a grid cell looks like to the VAE. The distance score is conditioned on g because glass in the patch raises the residual of clean tissue, and fat and glass have references of their own so that they are not scored as far from clean tissue. For each grid cell it takes the 16-channel VAE latent z (the posterior mean), the 16-channel noise residual r (the difference between predicted and added noise), and the glass share g of the patch. Clean reference grid cells of three kinds (H&E tissue, fat, and glass) were sampled from the 16 training slides, up to 3,000 per slide and kind. This gave 48,000 tissue, 45,049 fat, and 48,000 glass grid cells. Tissue grid cells were H&E-colored grid cells away from any annotation, and fat and glass grid cells were selected by color. For each kind we fitted a joint Gaussian of (z, r, g), with a small ridge added to the conditional covariance. A grid cell is scored by the Mahalanobis distance of its (z, r) from the Gaussian of each kind, conditioned on its g. The smallest of the three distances is kept. Each detector uses its own residuals on the same reference grid cells. Because these grid cells come from the section training slides, we call this the section reference.

The one-class Gaussian was chosen on grid cells of the training slides. It gave the highest mean AUC against clean tissue, above Gaussian mixtures, k-nearest neighbors, and a one-class support vector machine. A supervised linear classifier trained on the artifact labels did no better (Supplementary Table S2). The experiments on the mechanism in Section III-A are described in Supplementary Methods S3.

## *D. Biopsy training pools*

To test whether a clean pool with biopsy patches reduces the false alarms, two further detectors were trained with the same recipe and seeds but a different clean pool. Patches of 1,024 pixels were taken from the PANDA training slides where GrandQC called the tissue mostly normal and almost free of artifact, and each was inspected visually (Supplementary Methods S4). The biopsy-trained detector uses all 2,656 accepted biopsy patches, fewer than the 2,969 of the section pool because some slides ran out of admissible patches. The mixed-pool detector uses 1,485 patches of the section pool and 1,484 biopsy patches, both drawn at random, 2,969 in all. Each detector's anchor and clean reference statistics come from its own pool. The PANDA patches carry no pixel artifact labels, so the hinge term used the same artifact positions of the 16 TCGA training slides as before. The section reference holds no biopsy tissue, so for these two detectors the distance score was also computed with an own-pool reference, an exploratory analysis added after the first biopsy results. The own-pool reference was fitted in the same way, on 48,000 grid cells of each kind sampled from the detector's own clean training patches. For the mixed-pool detector, its 19 section patches from two slides were left out of this sampling, because they were read at about 5× rather than 10×. Because biopsy patches carry much glass, the two pools with biopsy patches differ from the section pool in both tissue type and glass share, so this study cannot tell which of the two causes a difference between the detectors.

## *E. Measures*

A grid cell is flagged when its score exceeds a threshold, which means that the detector marks it as a possible artifact. A flagged normal grid cell is a false alarm. On the development set and the biopsy sets, a detector's map is compared with the labels at each grid cell, pooled over all slides. Lowering the threshold traces the share of positive grid cells flagged against the share of normal grid cells flagged. Each grid cell enters with the number of its pixels in each class, so tumor pixels never count as normal tissue, in the curve or at the working point. They serve only for the tumor flag rate. Quality control may remove only a small share of normal tissue, so the primary measure is the area under this curve up to 10% flagged normal tissue, divided by 0.10. We call it the partial area under the curve, or partial area. A random score then gives about 0.05 and a perfect one 1.0. The working point used throughout is the threshold at which 5% of the normal tissue of a set is flagged. It is set separately for each map, over all slides of the set. The tumor flag rate is the share of tumor grid cells flagged at this point. A rise of more than 0.02 in the tumor flag rate over the comparison map was treated as a safety cost. False-alarm rates are also reported by the glass share of the covering patch and by the distance of the grid cell to the patch border.

On SlideGuard the organizers' server evaluates binary masks, so each map was thresholded at the 95th percentile of its smoothed scores, pooled over the tissue of all 53 slides, close to the 5% working point used elsewhere. The binary mask was then cleaned with a $5 \times 5$ closing followed by a $5 \times 5$ opening, in grid cells, which removes small isolated flags. The share of tissue flagged overall could therefore differ slightly between maps and from slide to slide. The server returns, per slide, the artifact Dice, precision and recall, and the artifact-free Dice, the Dice of tissue that is not artifact, all within the organizers' tissue boundary. A comparison is the mean of the per-slide differences over the 28 non-TCGA slides, slides with zero Dice included.

## *F. Statistics*

Differences between two maps were estimated as paired differences on the same grid cells. Confidence intervals come from a bootstrap. It resamples patients on the core needle biopsy set (10,000 replicates) and biopsies within each provider on the PANDA test subset (10,000). On the development set it resamples slides within the clean and artifact strata (20,000), and on SlideGuard slides (20,000). Each comparison was made separately for the two training seeds and then pooled. We call a change an improvement when it is positive in both seeds and the lower end of the pooled 95% interval is above zero. The mirror condition defines a loss. Any other result is reported as no difference shown. No correction for multiple comparisons was applied.

## *G. Implementation and record*

The analyses ran on NVIDIA A100 GPUs (software versions in Supplementary Methods S5). The evaluation outputs, the source data of the figures and tables, and the analysis scripts will be deposited on Zenodo upon acceptance. The adapters of the section-trained detector are available in an earlier deposit [16]. The training and inference code of the detector is available from the corresponding author on reasonable request.

# III. RESULTS

## *A. Where the false alarms come from*

The section pool lacks patches that are mostly glass, not patches at the tissue edge. In it, 23.2% of tissue lies within 256 pixels of glass inside its patch, against 20.7% in prostatectomy sections of AGGC22 [12]. Only 0.2% of its patches are less than half tissue, against 63% of the biopsy patches of AGGC22. The detector was therefore trained almost without patches that are mostly glass, which make up most biopsy patches.

Glass inside the patch causes a large part of the false alarms. On the development set, a random placement did no better than the unshifted grid. Choosing for each grid cell the placement whose patch holds the least glass raised the partial area over a random placement by 0.021 (95% CI 0.010 to 0.046). Choosing the placement with the most glass lowered it relative to the unshifted grid (difference −0.023, 95% CI −0.052 to −0.009). Only the amount of glass in the patch moved the result, so the shift itself was not the cause.

On biopsies too, the error of a grid cell rises with the glass share of the patch that covers it. Up to four patches of different glass share cover each grid cell. Within the same grid cell, the error rose with the glass share of the covering patch on the development set and on both biopsy sets, in both seeds (single-placement maps without the context margin). The fitted rise in reconstruction error from a covering patch with no glass to one entirely of glass was 0.073 (95% CI 0.060 to 0.086) on the development set, 0.087 (0.077 to 0.097) on the core needle biopsy set, and 0.082 (0.079 to 0.085) on the PANDA test subset. With the margin the rise was smaller, 0.058 to 0.066. We also fitted, within grid cells in the same way, whether each grid cell was flagged. Normal grid cells under patches at least half glass were flagged more often than those under patches less than a quarter glass. From the glass share alone, this fit predicted 1.1 to 1.2 times the observed excess on the development set and 1.6 to 2.0 times on the biopsy sets. It thus accounts for the whole excess but over-predicts it on biopsies (Supplementary Methods S7).

Glass raises the error of tissue mainly inside the VAE, wherever in the patch it lies. In the synthetic inputs, the error of the unchanged central tissue rose with the share of added white, which stands in for glass. Across layouts, it rose by 0.0045 to 0.0057 at 10% white, 0.012 to 0.018 at 25%, and 0.028 to 0.031 at 50% (section-trained detector, seed 42, one tissue tile). White placed only in the 128-pixel margin, which the transformer never sees, also raised the error of the same tissue. The rise was 0.020 to 0.021 at a share of 36%, in line with the other layouts at that share (Fig. 2a). Only the VAE sees the margin, so this part of the effect arises there. To find whether the white acts through the tissue's own latent or through neighboring latents, we exchanged latents between paired synthetic inputs with and without a white band (null embedding, both seeds). When only the latent of the central tissue came from the input with white, its error rose by 0.032, slightly more than with the whole input with white (0.029, band covering 50%, seed 42). When only the surrounding latents came from it, the error rose by 0.0086. The two parts do not add up to the whole. The surrounding latents carried a similar part also when the white lay outside the transformer's view, and in PixCell without adapters they carried none (Supplementary Methods S7). The white thus acts mainly through the tissue's own latent. A smaller part reaches the tissue through neighboring latents, which the VAE has also changed, and only in the adapted detector.

White enclosed by tissue did not act as glass did on biopsies. On the sections it lies mostly in large regions such as fat or large lumens. It raised the error on the development set (0.051 per unit share, 95% CI 0.011 to 0.065) but lowered it on both biopsy sets (−0.061 and −0.040). On the biopsies the lowering came from regions of white enclosed by tissue of 5 grid cells or more, and its sign varied between slides and patients. On the PANDA test subset, choosing placements by the least white enclosed by tissue lowered the partial area relative to a random placement (−0.013, 95% CI −0.027 to −0.003). The VAE account above does not predict this, and we have no explanation for it (Supplementary Methods S7).

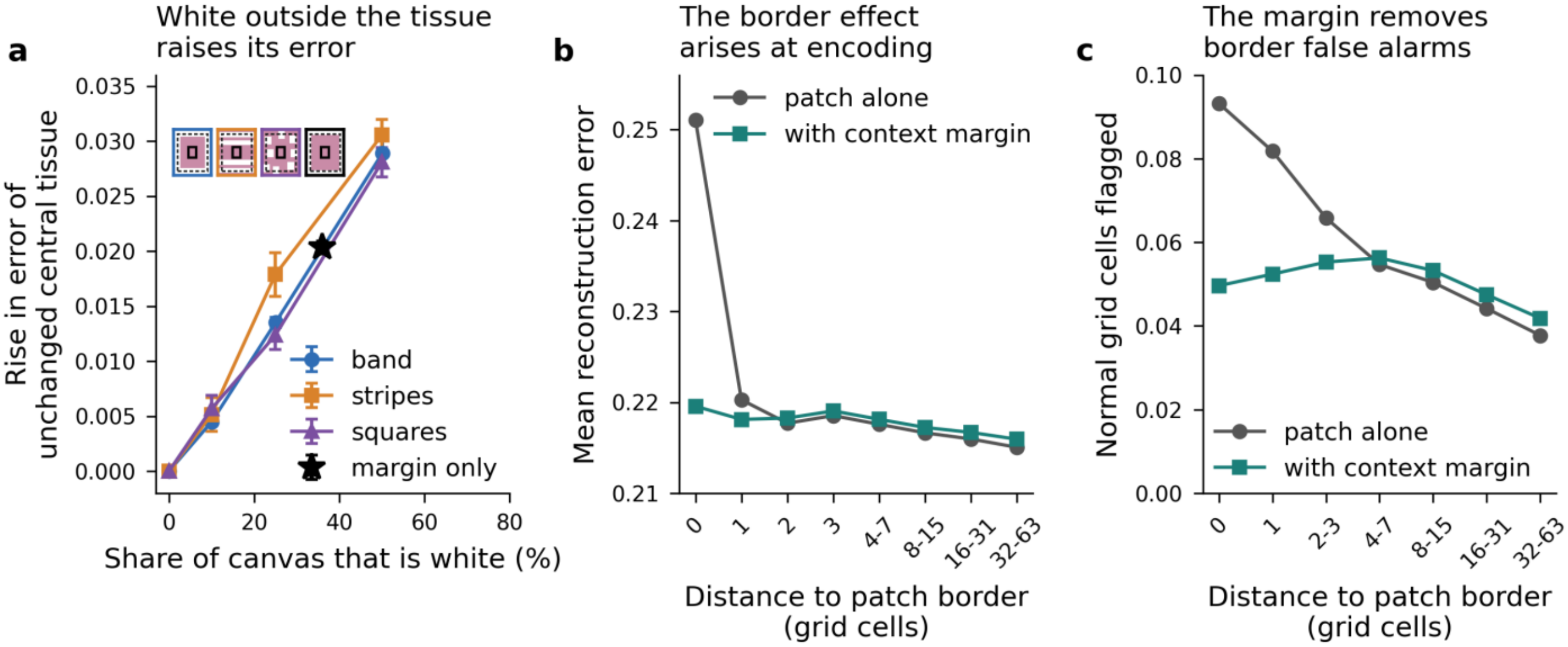

Fig. 2. The glass effect arises mainly in the VAE. (a) Rise in the error of unchanged central tissue against the share of a synthetic input painted white, as a band, stripes, or squares, or only in the context margin. Section-trained detector, seed 42, one tissue tile, null embedding. The bands at 10% and 25% lie within the margin. Points are means over 32 paired noise draws, with bars of one standard deviation. Icons are schematic, and the dashed square marks the patch that the transformer sees. (b) Mean reconstruction error of grid cells by distance to the patch border, with each patch encoded alone or with the context margin (section-trained detector, one seed, 246 patches of the 9 clean development slides). (c) Share of normal grid cells flagged at 5% flagged normal tissue, by distance to the patch border, without and with the context margin (development set, one noise draw).

Grid cells on the patch border have a higher error than those in the patch interior. The error of the outermost ring of grid cells was 16.7% higher than that of the patch interior (0.251 against 0.215, Fig. 2b). Encoding the same patches with the context margin removed 90% of this excess (95% CI 81% to 96%). The excess too therefore arises in the VAE, which sees no pixels beyond the patch. On the development set at 5% flagged normal tissue, normal grid cells on the patch border were flagged 0.093 of the time, against 0.038 in the patch center (one noise draw).

Hiding the glass from the model did not help. If the transformer reacted to glass tokens, masking them would help. On the development set, masking glass positions in the transformer's attention left the partial area unchanged compared with no masking (difference −0.0017, 95% CI −0.0071 to +0.0014, one seed). Filling the glass, by image inpainting or by the diffusion model itself, raised the error of the tissue next to the fill. In a visual check of 16 patches, both fills raised the flagged share of clean tissue next to the fill (Supplementary Methods S3). Only patches that really held less glass helped, as in low-glass placement averaging.

The conditioning enters the transformer through the cross-attention layers, so it could carry the glass effect. Changing it at scoring changed detection but not the dependence on glass. With the mean UNI2-h embedding, which is close to the conditioning used in the denoising term of training, in place of the null embedding, the partial area on the development set fell (difference −0.032, 95% CI −0.056 to −0.017, both seeds). Removing the adapters from the cross-attention layers left it unchanged (+0.0001, −0.008 to +0.011). In both settings, normal grid cells under patches more than half glass were still flagged about nine to ten times as often as those under patches with no glass, as with the null embedding (Supplementary Methods S8).

## *B. Changes that need no retraining*

The context margin removed the border excess. With the margin, normal grid cells on the border were flagged 0.050 of the time and grid cells in the center 0.042. The profile was almost flat (Fig. 2c). On the development set, the margin raised the partial area over encoding each patch alone by 0.0020 (95% CI 0.0005 to 0.0041), a small gain for 1.56 times the VAE cost. With one seed, compared on the same noise draw, this does not meet our criterion for an improvement.

Low-glass placement averaging gave a larger gain than the margin. On the development set, without the margin and over both training seeds, it raised the partial area over the single placement by 0.034 (95% CI 0.018 to 0.063). It also beat averaging all four placements, by 0.011 (0.002 to 0.029). Both averaging and avoiding glass therefore contribute. Fig. 3a shows the rule on one normal grid cell of the development set. Three of its four placements put the grid cell in a patch that is about half glass or more. Only the placement with the least glass is kept, and this halves the error of the grid cell.

On single-placement maps of the development set, the glass-conditioned distance score raised the partial area over the reconstruction-error score by 0.058 (95% CI 0.014 to 0.123). Its further gain on top of low-glass placement averaging was not shown (0.037, −0.008 to +0.092). With all three changes, the full pipeline, the partial area reached 0.936 and 0.951 for the two seeds. The reconstruction-error score from a single placement with the margin reached 0.871 and 0.879. The difference was 0.069 (95% CI 0.026 to 0.134). These are results on a set that guided the design, and they are descriptive.

On SlideGuard, whose labels were never seen, we compared the full pipeline with the single-placement reconstruction-error maps without margin. The full pipeline combines the context margin, low-glass placement averaging, and the glass-conditioned distance score. On the 28 non-TCGA slides it raised artifact Dice from 0.216 to 0.258, by 0.042 (95% CI 0.003 to 0.086) or 19% of the baseline, with a positive difference in both seeds. The gain came through recall, which rose by 0.061 (0.019 to 0.105). No difference was shown in artifact-free Dice (−0.0084, −0.0196 to +0.0005). The full pipeline flagged slightly more tissue overall than the comparison maps (4.9% against 4.6%), so part of the gain in recall may come from the larger flagged area. On the 25 TCGA slides the difference was 0.012 (−0.013 to +0.050), which is not an improvement by our criterion. On the non-TCGA slides no part was shown to help on its own. The context margin with low-glass placement averaging gave +0.011 (95% CI −0.006 to +0.029), and the distance score on top of them +0.031 (−0.003 to +0.068). Only the three changes together were shown to raise artifact Dice.

On the biopsy sets, low-glass placement averaging raised the partial area of the section-trained detector on the PANDA test subset (0.014, 95% CI 0.003 to 0.027, and 0.013, 0.001 to 0.027, for the two seeds). No difference was shown on the core needle biopsy set (0.031, −0.011 to +0.069, and 0.015, −0.022 to +0.047).

## *C. Training on biopsies*

On the core needle biopsy set, both detectors trained with biopsy patches found more artifact than the section-trained detector, all with the reconstruction-error score (Table I). The biopsy-trained detector raised the partial area from 0.172 to 0.261, by 0.089 (95% CI 0.039 to 0.140) or 52% of the baseline, and the mixed-pool detector to 0.227, by 0.055 (0.031 to 0.077) or 32%. Both also flagged more tumor at 5% flagged normal tissue. The rise was 0.093 and 0.044 for the two seeds of the biopsy-trained detector and 0.023 and 0.009 for the mixed-pool detector. The first thus incurred the safety cost, a rise above 0.02, in both seeds and the second in one.

TABLE I

Partial area under the curve up to 10% flagged normal tissue (seed 42 / seed 7), with the context margin and low-glass placement averaging, on the two biopsy sets. In brackets, the tumor flag rate at 5% flagged normal tissue. Section ref., glass-conditioned distance score with the section reference. Own-pool ref., the same score with each detector's own clean pool as reference. For the section-trained detector the own pool is the section pool, so its own-pool entry is the section-reference entry (—). A random score gives about 0.05.

| Set | Detector | Reconstruction-error score | Section ref. | Own-pool ref. |
| --- | --- | --- | --- | --- |
| Core needle biopsy | Section-trained | 0.186 / 0.158 (0.062 / 0.072) | 0.105 / 0.089 (0.003 / 0.002) | — |
| Core needle biopsy | Biopsy-trained | 0.276 / 0.245 (0.156 / 0.116) | 0.072 / 0.056 (0.022 / 0.012) | 0.234 / 0.213 (0.170 / 0.131) |
| Core needle biopsy | Mixed-pool | 0.246 / 0.208 (0.085 / 0.081) | 0.128 / 0.081 (0.011 / 0.003) | 0.193 / 0.141 (0.033 / 0.016) |
| PANDA test | Section-trained | 0.242 / 0.228 (0.042 / 0.041) | 0.333 / 0.330 (0.029 / 0.024) | — |
| PANDA test | Biopsy-trained | 0.309 / 0.306 (0.056 / 0.055) | 0.324 / 0.325 (0.027 / 0.026) | 0.417 / 0.417 (0.070 / 0.071) |
| PANDA test | Mixed-pool | 0.270 / 0.278 (0.047 / 0.049) | 0.358 / 0.347 (0.030 / 0.029) | 0.419 / 0.416 (0.043 / 0.041) |

On the PANDA test subset the biopsy-trained and mixed-pool detectors again raised the partial area over the section-trained detector, by 0.072 (95% CI 0.024 to 0.123) and 0.039 (0.011 to 0.081). Their tumor flag rate rose by at most 0.014. These biopsies come from the same two centers and scanners as the PANDA training slides, and possibly from the same patients. This set therefore favors the two detectors.

The two detectors differ on sections. On the development set the biopsy-trained detector lost partial area (difference −0.204, 95% CI −0.415 to −0.005). The mixed-pool detector matched the section-trained detector (difference +0.006, 95% CI −0.013 to +0.028). Training on biopsies alone thus raised the partial area on biopsies and lowered it on the development set, while the mixed pool showed no loss on sections.

## *D. The better score differed between the biopsy sets*

The glass-conditioned distance score with the section reference helped on the PANDA test subset. It did not help on the core needle biopsy set (Table I). On the PANDA test subset it raised the section-trained detector's partial area by 0.096 (95% CI 0.049 to 0.147) and flagged less tumor. On the core needle biopsy set it was lower than the reconstruction-error score in both seeds (difference −0.075, 95% CI −0.171 to +0.032). It flagged almost no tumor there (0.003 and 0.002), but most of its false alarms fell on dense tissue, that is, normal tissue covered by patches with less than a quarter glass. There the distance score of the section-trained detector flagged 0.129 and 0.135 of normal grid cells, and the reconstruction-error score 0.015. With the same score, the biopsy-trained and mixed-pool detectors flagged 0.168 to 0.192 of this tissue. Fig. 3b shows one window of normal tissue that is less than half glass. There the glass-conditioned distance score flagged about half of the tissue, and the reconstruction-error scores of the section-trained and mixed-pool detectors about 1%.

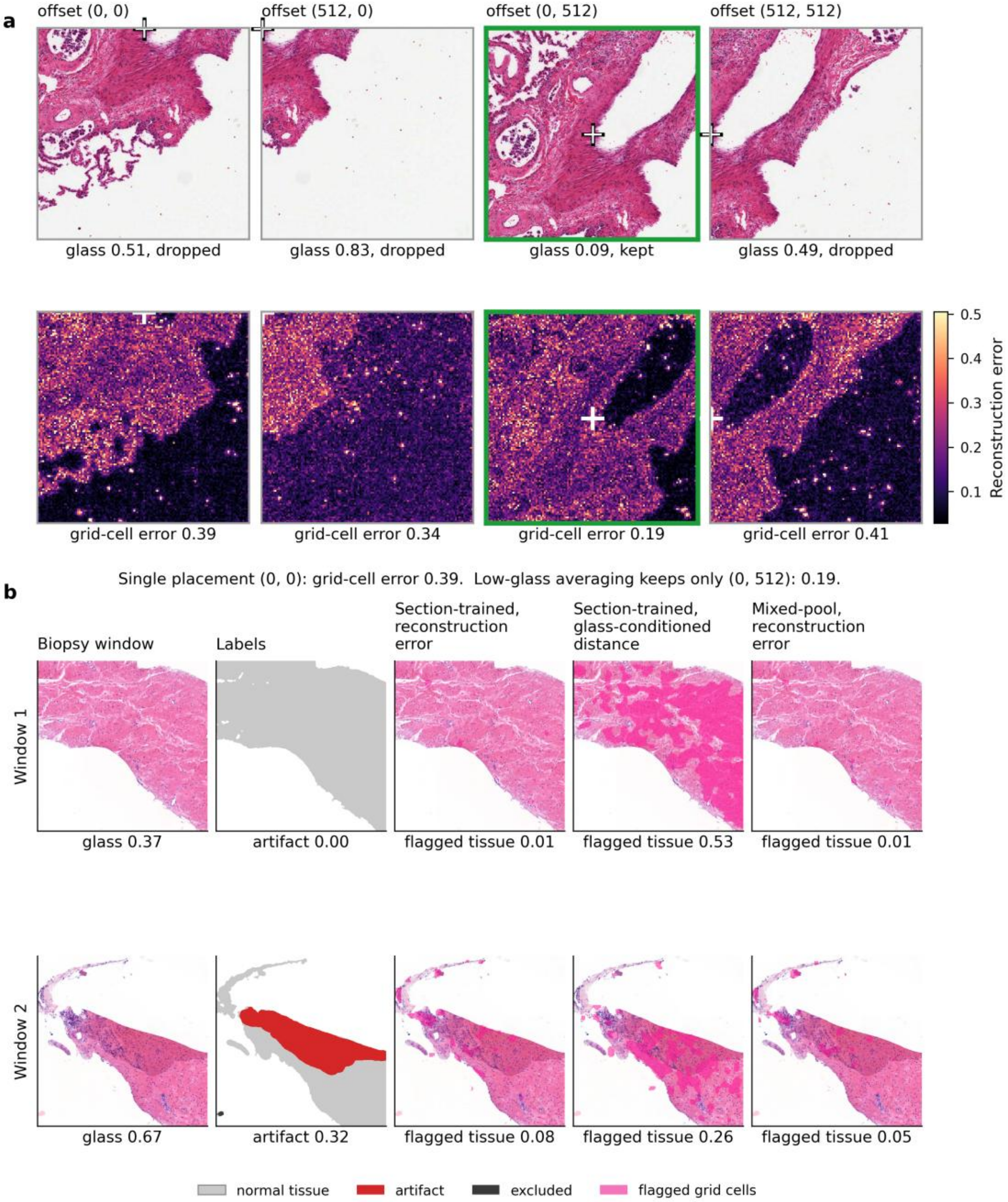

Fig. 3. Examples chosen by a fixed rule. (a) The normal grid cell (cross) of a development slide whose four patches differ most in glass, among grid cells with a nearly glass-free placement. Top, the four 1,024-pixel patches with their glass shares. Bottom, the reconstruction error of the section-trained detector on one color scale. Low-glass placement averaging keeps the placement with the least glass (green frame). (b) Two 1,024-pixel windows of the core needle biopsy set: the normal window, less than half glass, where the distance score flags the most tissue (window 1), and the window with the largest annotated artifact share, from another slide (window 2). Columns show the window, the pathologists' labels and the flags of three maps with low-glass placement averaging, each at 5% flagged normal tissue over the set. Below each map, the share of the window's tissue flagged. Images from [8], CC BY 4.0.

A reference built from each detector's own pool raised the partial area of the distance score on the core needle biopsy set, but not above the reconstruction-error score. The gain was 0.159 (95% CI 0.077 to 0.238) for the biopsy-trained detector and 0.062 (0.023 to 0.104) for the mixed-pool detector. It still flagged 0.163 to 0.233 of dense tissue, and it flagged more tumor. It also stayed below the reconstruction-error score of the same detectors (differences −0.037 and −0.060, both intervals including zero). On the PANDA test subset the same reference gave the highest partial areas on that set, 0.419 and 0.416 for the mixed-pool detector.

No map both found the most artifact and flagged the least tumor. On the core needle biopsy set, the reconstruction-error score of the biopsy-trained detector found the most artifact. It also flagged 1.6 to 2.5 times as much tumor as the reconstruction-error score of the section-trained detector. With every detector, the glass-conditioned distance score with the section reference flagged the least tumor and found the least artifact. On the PANDA test subset the same score found more artifact than the reconstruction-error score and flagged less tumor.

On the development set, adding the UNI2-h embedding of the tissue raised the recall of air bubbles, so we tested it on both biopsy sets with a question stated before they were scored. Adding 16 principal components of the UNI2-h embedding of each 256-pixel block to the distance score made no difference in partial area on the core needle biopsy set (−0.019, 95% CI −0.033 to +0.011) or on the PANDA test subset (+0.001, −0.007 to +0.010). Supplementary Methods S6 describes this variant.

## IV. DISCUSSION

### *A. Glass acts mainly through the VAE*

A large part of the false alarms of the section-trained detector on biopsies comes from glass inside the input patch, on sections and on biopsies alike, and not from a lack of tissue edges in its training pool. On synthetic inputs built from a section, the effect arose mainly in the VAE, before the diffusion transformer. White added far from the tissue raised the error of the unchanged central tissue. White placed only in the margin, which the transformer never sees, raised it as much as the other layouts of the same share predicted. Exchanging latents showed that the white acts mainly through the tissue's own latent. A smaller part reaches the tissue through neighboring latents that the VAE has also changed, and only in the adapted detector. The patch-border effect also comes from the VAE, which sees no pixels beyond the patch. Every detector built on a latent diffusion model encodes its input in this way before any scoring. We therefore expect patches that are mostly glass to raise the error of other latent-diffusion detectors as well. This is an interpretation, since the study tests one detector family scored with one pairing of timestep label and noise.

The mechanism also explains why hiding the glass did not help. Masking acts only on glass tokens in the transformer. In our reading, most of the effect is carried by the tissue's own latent, which masking leaves unchanged. Filling the glass with synthetic tissue replaces one unfamiliar input with another. Only real absence of glass helped, as in the placements that contain the least of it. A diffusion detector for fundus images shows a related pattern [17]. There, averaging reconstructions made with complementary stripes of the image hidden improved detection over either stripe direction alone. The authors relate this ensemble to fewer false positives.

### *B. What to use, and what to report*

The context margin and low-glass placement averaging need no retraining. The margin adds about half again to the VAE's work and removes the border effect, and placement averaging needs four passes of the detector per region and gave the larger gain on the development sections. Together with the glass-conditioned distance score, they improved artifact detection on sections from centers that the detector had never seen. The gain came mostly from finding more of the artifact.

Which clean pool to train on depends on whether the detector must serve biopsies alone or both tissue types. On the core needle biopsy set, changing the training pool raised the partial area more than changing the score. In an earlier preprint we found that the tissue-detection step used to build the clean pool matters [18]. It decides which normal tissue the detector learns, and with it the false alarms on clean slides. The present results suggest that the tissue type or the glass share of the training patches also matters. Our pools change both together, so we cannot tell which of them caused the gains on biopsies. A pool of biopsies alone improved biopsy detection but lost much of the performance on sections, so it suits a laboratory that sees only biopsies. The mixed pool improved detection on both biopsy sets with no loss shown against the section-trained detector on the development sections. It is the better choice for a single model that must serve both tissue types. Its one caveat is that it flagged slightly more tumor on the core needle biopsy set.

No map both found the most artifact and flagged the least tumor. This trade-off is invisible to a metric that counts only artifact found against normal tissue flagged. Removing tumor may harm the analysis that follows more than leaving an artifact in place. We therefore suggest that artifact detectors report their tumor flag rate at a stated working point, as we did for every biopsy map here.

### *C. Why the distance score differed between the biopsy sets*

The glass-conditioned distance score helped on the PANDA test subset but not on the core needle biopsy set, and the two sets differ in reference standard as well as in site. The positives of the PANDA test subset come from a supervised detector, those of the core needle biopsy set from pathologists. On the core needle biopsy set the score spent its false alarms on dense normal tissue with little glass. A reference built from each detector's own clean pool did not remove this. With the own-pool reference, the distance score flagged more artifact and more tumor at the same working point, but not fewer false alarms on dense tissue. In this exploratory analysis on PANDA, where the reference tissue came from the same centers and scanners as the test biopsies, the same reference gave the highest partial areas.

One reading is that the reference acts as a site calibration. It would then work best when built from clean tissue of the same laboratory and scanner as the slides it scores. The core needle biopsy set comes from another laboratory and other scanners, and no clean tissue from that site was available to us. This reading is a hypothesis. Testing it needs clean slides from a laboratory not yet seen. They would be used once to build the reference and then held apart from the slides that are scored. Until then, the reconstruction-error score is the more dependable artifact detector for biopsies from a new site, at the cost of more flagged tumor.

### *D. Limitations*

The test sets were reused or small. No biopsy set with pixel-level artifact labels was untouched by this study. The core needle biopsy set had been scored earlier with the section-trained detector, and 27 of its slides had been used in other work of ours. The biopsy-trained and mixed-pool detectors were scored on it only once. The set is small, with artifact on 20 of its 37 slides. The development sections were used throughout, and every result on them, the mechanism included, is descriptive.

The two biopsy sets differ in reference standard, and the PANDA sets share sources. The positives of the PANDA test subset come from a supervised detector rather than from pathologists. The PANDA training slides and test biopsies may share patients, which favors the two detectors trained with biopsy patches. GrandQC also selected the PANDA training patches, so the PANDA labels and the biopsy training pools share one detector's judgment. This may further favor these two detectors. SlideGuard contains sections only, and its labels are held by the organizers, so results by artifact type were not available.

The evidence for the mechanism is weaker on biopsies than on sections. The controlled evidence for glass comes from sections and synthetic inputs. On biopsies it comes from comparing patches that cover the same grid cell. These patches also differ in the rest of the tissue they hold. The evidence that the effect arises mainly in the VAE comes from synthetic inputs built from one tissue tile and from the patch border on sections. It was not tested on biopsy patches. Our glass share counts fat at the tissue edge as glass, so part of the effect attributed to glass may come from such fat. White enclosed by tissue lowered the error on biopsies, which our account does not explain.

Several design choices were not varied. The effect of the context margin on detection was tested only on sections. All biopsy maps used it, except in the analysis within grid cells. On the biopsies, the glass share and the restriction to tissue come from two different tissue masks. All maps compared on one set share the same restriction, so the comparisons within a set do not depend on it. The analysis with each detector's own clean reference was added after the first biopsy results and is exploratory. All biopsies are prostate, each detector was trained with two seeds, and no correction for multiple comparisons was made. The terms of the training loss differ in conditioning. The denoising term used Gaussian draws, and the anchor and hinge terms the null embedding that is also used at scoring. A recipe with one conditioning throughout was not tested. The detector scores with the timestep label $t = 800$ on noise of step 199, a pairing that follows from how our implementation adds noise. A detector trained and scored with matched label and noise may detect artifacts differently. The glass effect in the VAE does not depend on this pairing, since the VAE acts before noise is added.

## V. CONCLUSION

A diffusion-based artifact detector trained on resection sections raises false alarms on prostate biopsies. A large part of them comes from the glass inside each input patch, which acts mainly through the VAE of the latent diffusion model. On sections from unseen centers, only the combination of the context margin, low-glass placement averaging, and the distance score was shown to improve detection without retraining. Low-glass placement averaging also helped on one of the two biopsy sets. A clean training pool that mixes sections and biopsies improved both biopsy sets with no loss shown on the development sections. The distance score helped on one biopsy set but not on the other, and the two sets differ in site and in who labeled them. In an exploratory analysis, the result depended on how close the reference tissue is to the slides being scored. Because every choice moves the amount of tumor flagged as artifact, quality-control tools should report this cost beside their detection performance.

## ACKNOWLEDGMENT

Computing resources were provided by the University of Piraeus, NVIDIA DGX GPU Cluster. We thank Saeed Hassanpour for permission to submit predictions on, and report scores for, the Dartmouth Lung Cancer Histology Dataset.

Analysis and figure scripts, and drafts of the manuscript text of all sections, were written with the assistance of Claude (Anthropic) under the authors’ direction. All experiments were run by the authors, all reported numbers were checked against the experiment outputs that will be released with the paper, and the authors take full responsibility for the content.

## DATA AND CODE AVAILABILITY

The datasets are public under their own terms: the TCGA slides with the AIRAQC annotations [10], SlideGuard [7], scored on its organizers' server, the core needle biopsy set [8], PANDA [9], and AGGC22 [12]. The Dartmouth slides of SlideGuard are available from their owners under a research-use agreement [11]. The evaluation outputs, the source data of the figures and tables, and the analysis scripts will be deposited on Zenodo upon acceptance. The adapters of the section-trained detector, for both training seeds, are available in an earlier deposit [16]. The training and inference code of the detector is available from the corresponding author on reasonable request.

# Supplementary Material

*Glass Inside the Patch: Explaining and Reducing False Alarms of a Diffusion-Based Artifact Detector on Prostate Biopsies*

## Supplementary Methods

### *S1. Synthetic inputs*

A single clean tissue tile from a TCGA training slide was mirror-tiled over the 1,280-pixel canvas that the VAE encodes. White, standing in for glass, was then painted outside a protected central box. It formed bands, stripes or squares covering 10%, 25% or 50% of the canvas, or filled only the 128-pixel context margin (36% of the canvas). The central box was the same in every image, and its error was measured three grid cells inside it. Any change in that error therefore came from the added white alone.

### *S2. Training recipe and noise pairing*

The low-rank adapters (rank 16, alpha 16) sit on the query, key, value and output projections of the attention layers of PixCell-1024 (224 weight matrices), 8,257,536 trainable parameters in all. Each detector was trained for 1,000 steps with AdamW (learning rate $1 \times 10^{-5}$, batch size 4) on clean patches of $1,024 \times 1,024$ pixels read at 10×. Two of the 16 training slides have no 10× level, and their patches were read at about 5×. These are 30 of the 2,969 patches of the section pool. The denoising loss is the squared noise-prediction error on clean patches, with timestep labels drawn uniformly from 1 to 999. In the denoising term, the conditioning input is replaced at every step by a fresh Gaussian draw from the statistics of UNI2-h embeddings.

Two terms were added to the loss. An anchor term (weight 1.0) lowers the error of four clean patches per step. It uses PixCell's null embedding as conditioning, as at scoring, and timestep labels between 750 and 850. A hinge term (weight 0.1) raises the smoothed error at annotated artifact positions of the training slides. It does so until that error reaches a running 99th percentile of the smoothed error on clean tissue. The hinge term also uses the null embedding. Both terms are measured on a logarithmic scale and only in the interior of each patch.

At scoring, the transformer receives the timestep label $t = 800$ together with a latent noised to the level of diffusion step 199 (signal coefficient 0.81). This pairing follows from how the noise was added in our implementation, and in training every timestep label was paired with noise in the same way, as label 800 is paired with step 199 at scoring. In a diagnostic on the development set, only this pairing detected artifacts well, both for the detector and for PixCell-1024 without adapters. The adapters also improved detection only at this pairing (Table S1).

### *S3. Experiments on the mechanism*

Each slide was tiled with four patch grids, shifted by (0, 0), (512, 0), (0, 512) and (512, 512) pixels at 10×, so that up to four patches cover each grid cell. The glass share of a patch is the share of its area outside the Otsu tissue mask: pixels whose saturation is above, or whose HSV value is below, an Otsu threshold on a thumbnail of at most 2,000 pixels, resized to the grid cells by nearest neighbor, with holes filled on the whole slide's mask. Filling holes counts white enclosed by tissue, such as the lumens of fat cells, as tissue. White open to the background, including fat at the tissue edge, counts as glass. For the least-glass placement, each grid cell took its error from the covering patch with the lowest glass share. Ties went to the first grid. For the most-glass placement it took the highest. For the random placement it took a covering patch at random, in 10 draws. The unshifted grid is the (0, 0) grid alone. These choices used the tissue mask only, never the error.

For the attention mask, transformer tokens ($16 \times 16$ pixels) that contain no tissue were removed from the keys of every self-attention layer, so that no token attends to them. Each masked map was compared with an unmasked map made with the same draws from the VAE posterior and the same noise. Glass was filled in 16 patches, by OpenCV inpainting (Telea) of the RGB patch and by RePaint-style generation with the detector itself under the null embedding, with the tissue latent kept fixed. These patches were inspected visually.

For the border analysis, grid cells were grouped by their distance to the patch border, in grid cells. The outermost ring is distance 0, and the interior is distance 32 to 63. The 246 patches of the 9 clean development slides whose 128-pixel margin lies inside the slide were encoded alone and with the margin. The share of the border excess removed is one minus the ratio of the two excesses. Its interval comes from a bootstrap over the 9 slides (2,000 replicates, percentile interval).

## *S4. Admission of biopsy patches to the training pools*

The PANDA training slides were tiled into 1,024-pixel patches at 10× with a stride of 512. A patch was admitted when tissue covered at least a quarter of it. GrandQC also had to call at least half of that tissue normal and at most 5% of it artifact. Eight admissible patches per slide were drawn at random and inspected visually on contact sheets. Patches with ink or any uncertain finding were rejected and replaced from the same slide.

## *S5. Software*

The analyses used PyTorch 2.5.1, diffusers 0.31.0 and peft 0.19.1 on NVIDIA A100 GPUs with 40 GB of memory.

## *S6. Distance score with foundation-model features*

This variant adds to the latent z and the residual r of each grid cell a 16-dimensional summary of the UNI2-h embedding of the 256-pixel block that contains it, taken as the first 16 principal components fitted on UNI2-h embeddings of AIRAQc slides. The reference grid cells, the glass share, low-glass placement averaging and smoothing are the same as for the glass-conditioned distance score. It was compared with that score for the section-trained detector on both biopsy sets.

## *S7. Glass within grid cells and the route through the model*

*Within grid cells.* We used the stored single-placement maps of the four grid placements, made without the context margin, for both seeds of the section-trained detector. Normal grid cells, defined as for each set's curves, entered when all four placements covered them. For each covering patch we split the non-tissue area into the glass share g (Section II-C) and the share of white enclosed by tissue, which hole filling on the slide's mask counts as tissue. The error of each grid cell and placement was centerd within the grid cell, together with both shares and indicators of the distance to the patch border (0, 1 and 2–3 grid cells, against 4 or more). An ordinary least-squares fit then gave the change in error per unit of each share with the grid cell held fixed. Intervals come from a bootstrap over slides, or over patients for the core needle biopsy set (2,000 replicates, percentile). We report a share as acting within the grid cell when its coefficient was positive in both seeds and the lower end of the seed-pooled interval was above zero. To compare with the excess seen between grid cells, we took normal grid cells whose unshifted patch was at least half glass and those whose patch was less than a quarter glass. A second fit, with the flag of the grid cell as outcome, predicted the excess in flag rate from the differences in both shares between the two groups. We divided this prediction by the observed excess, separately for each seed (Table S3).

*Enclosed white by size.* To see what the coefficient of enclosed white reflects, its share was split by the full size of each enclosed component on the slide's mask: fewer than 5 grid cells, 5 to 49, and 50 or more. The three shares sum to the enclosed-white share of each patch. On the core needle biopsy set the coefficient was positive for the smallest components, and on the PANDA test subset its interval included zero. On both biopsy sets it was negative for the two larger classes. On the development set only the largest class had a positive coefficient (Table S3b). Fitted separately for each patient or image with at least 5,000 normal grid cells, the coefficient of all enclosed white was negative for 16 of 32 patients of the core needle biopsy set and for 188 of 288 images of the PANDA test subset, with the coefficient averaged over the two seeds. Across deciles of enclosed white, the mean residual error varied by about 0.002 to 0.003 on the biopsy sets and 0.008 on the development set. The rise of the error with the glass share was weaker where more of the patch was enclosed white. The interaction of the two shares was −0.12 (−0.20 to −0.07) on the development set, −0.31 (−0.46 to −0.16) on the core needle biopsy set and −0.49 (−0.57 to −0.42) on the PANDA test subset.

*Exchanging latents.* For the canvases of S1 at a white share of 25% and 50% and with white in the margin only, we built two mixed latents in each of 32 paired draws. Both canvases of a pair shared the same sample from the VAE posterior and the same noise. In the first, only the latent positions of the central box came from the canvas with white. In the second, all positions except the central box did. We compared the rise in the error of the central box with that of the whole white canvas. Only the 50% layout places white inside the transformer's view. There, with the null embedding and $t = 800$, the rises were 0.032 and 0.0086 against 0.029 for the section-trained detector with seed 42, and 0.034 and 0.0092 against 0.033 with seed 7. In PixCell without adapters they were 0.056 and 0.0004 against 0.058. At 50%, the same held with the mean UNI2-h embedding and with a Gaussian draw, for both seeds, and with label 199 on noise of step 199, which was run for seed 42 only. With the band at 25% and with white in the margin only, where the transformer sees no white, the surrounding latents carried 0.25 to 0.40 of the full rise at $t = 800$, more with the mean or Gaussian conditioning than with the null embedding. Across all settings of the adapted detector, the two exchanges together gave 1.2 to 1.4 times the full rise, against 1.0 to 1.1 in PixCell without adapters. An exchanged latent has a seam at the edge of the box that neither canvas has. A seam-only control was not run. The white changed the latent of the central box by 12% of its norm at 50%. The error of decoding the latent back to pixels did not change (mean absolute error about 10.6 on a 0–255 scale).

## *S8. Conditioning at scoring*

The development set was scored again with the unshifted placement and the context margin, with the same noise as in the paper. Four settings were compared for both seeds: the null embedding, the mean of the UNI2-h embeddings used for the Gaussian draws in training, given to all 16 tokens, the null embedding with the adapters on the keys and values of the cross-attention removed, and the null embedding with all cross-attention adapters removed (112 modules, with self-attention unchanged). The last setting was also scored with the mean embedding. Differences in partial area use the slide bootstrap of the development set (20,000 replicates). Table S4 also gives the ratio of the flag rate of normal grid cells under patches more than half glass to that under glass-free patches. Removing only the key and value adapters of the cross-attention raised the partial area by 0.004 (0.001 to 0.009), a small difference that we did not pursue. With the mean embedding, removing all cross-attention adapters raised the partial area by 0.017 (0.005 to 0.038) over the mean embedding with adapters.

# Supplementary Tables

TABLE S1

Pairing of the timestep label with the applied noise level. Partial area under the curve up to 10% flagged normal tissue on the development set, with 95% confidence intervals from the slide bootstrap of Section II-F, for the reconstruction-error score from a single placement with the context margin (seed 42, one noise draw). PixCell-1024 without adapters is the pretrained model with no fine-tuning. The last column is the section-trained detector minus PixCell-1024 without adapters, given to four decimals so that the sign of the small differences shows. A random score gives about 0.05. Results on the development set are descriptive.

| Timestep label and applied noise | Section-trained detector | PixCell-1024 without adapters | Difference |
| --- | --- | --- | --- |
| Label 800, noise of step 199 (used throughout) | 0.871 (0.774 to 0.930) | 0.541 (0.339 to 0.692) | +0.3293 (+0.2191 to +0.4643) |
| Label 800, noise of step 800 | 0.120 (0.061 to 0.221) | 0.120 (0.062 to 0.253) | −0.0001 (−0.0547 to +0.0198) |
| Label 199, noise of step 199 | 0.022 (0.009 to 0.045) | 0.021 (0.009 to 0.041) | +0.0016 (−0.0002 to +0.0047) |
| Label 199, noise of step 800 | 0.084 (0.072 to 0.102) | 0.088 (0.076 to 0.105) | −0.0036 (−0.0246 to +0.0218) |

TABLE S2

Choice of the scorer for the glass-conditioned distance score, made on grid cells of the 16 training slides before any evaluation set was scored. Each scorer uses the VAE latent $z$ and the noise residual $r$ of the section-trained detector (seed 42, one noise draw, no smoothing). The glass share of the patch was added afterwards, as conditioning of the chosen Gaussian (Section II-C). The reference kinds are clean H&E tissue, fat and glass (48,000, 45,049 and 48,000 grid cells). Every scorer was fitted leaving one slide out: the reference grid cells, and for the linear classifier the labeled grid cells, came from the other 15 slides, and each grid cell was scored when its own slide was held out. The Gaussian keeps the smallest distance over the three kinds and the mixture the highest density, whereas k-nearest neighbors and the one-class SVM use the three kinds pooled into one reference set. Values are the area under the ROC curve of each annotated artifact type (out-of-focus 18,000, fold 21,085, pen mark 15,044 and air bubble 6,235 grid cells) against the clean H&E tissue grid cells, and their mean. The last column gives the share of fat and glass grid cells flagged at the threshold that flags 5% of clean tissue. Gaussian mixtures had four components per kind, k-nearest neighbors used $k = 10$ over up to 20,000 reference grid cells per kind, and the one-class SVM used $\nu = 0.05$ on up to 3,000 grid cells per kind. The linear classifier is an L2-penalised logistic regression with balanced classes, trained on the four artifact types against tissue, fat and glass, and is shown as a supervised reference. A flexible scorer would have replaced the Gaussian only if its mean AUC were at least 0.01 higher and its fat and glass flag rates at most 0.02 higher. The best of them, the Gaussian mixture, was 0.018 lower. These are raw grid cells of slides seen in training, so the values are not comparable with the partial areas of the main text.

| Scorer | Mean AUC, $z + r$ | Out-of-focus | Fold | Pen mark | Air bubble | Mean AUC, $z$ only | Fat / glass flagged |
| --- | --- | --- | --- | --- | --- | --- | --- |
| One Gaussian per kind (used) | 0.834 | 0.872 | 0.796 | 0.957 | 0.710 | 0.719 | 0.020 / 0.071 |
| Gaussian mixture per kind | 0.816 | 0.845 | 0.788 | 0.952 | 0.679 | 0.709 | 0.011 / 0.018 |
| k-nearest neighbors | 0.778 | 0.778 | 0.775 | 0.930 | 0.629 | 0.698 | 0.007 / 0.007 |
| One-class SVM | 0.781 | 0.795 | 0.776 | 0.922 | 0.633 | 0.768 | 0.013 / 0.018 |
| Linear classifier on artifact labels (supervised) | 0.798 | 0.762 | 0.817 | 0.874 | 0.738 | 0.784 | 0.000 / 0.000 |
| Reconstruction-error score (raw grid-cell error) | 0.714 | 0.741 | 0.713 | 0.818 | 0.584 | — | 0.042 / 0.020 |

TABLE S3

Glass within grid cells. Change in reconstruction error per unit share with the grid cell held fixed, seed-pooled, 95% CI by bootstrap over slides or patients. Predicted / observed excess: excess in flag rate of normal grid cells under patches at least half glass over those under patches less than a quarter glass, predicted by the fit within grid cells with the flag as outcome, divided by the observed excess. Least-glass vs random: difference in partial area. Maps without the context margin. —, not computed.

| Set | Glass share, per unit (95% CI) | Enclosed white, per unit (95% CI) | Predicted / observed excess (seed 42 / 7) | Least-glass vs random placement (95% CI) |
| --- | --- | --- | --- | --- |
| Development | +0.073 (0.060 to 0.086) | +0.051 (0.011 to 0.065) | 1.16 / 1.12 | +0.021 (0.010 to 0.046) |
| Core needle biopsy | +0.087 (0.077 to 0.097) | −0.061 (−0.112 to −0.006) | 1.98 / 1.90 | — |
| PANDA test | +0.082 (0.079 to 0.085) | −0.040 (−0.066 to −0.018) | 1.69 / 1.57 | +0.023 (0.007 to 0.044) |

TABLE S3B

Enclosed white by size of component. Change in reconstruction error per unit share of enclosed white in each size class (full component size on the slide's mask, in grid cells), with the glass share and the border indicators in the same fit and the grid cell held fixed. Seed-pooled, 95% CI by bootstrap over slides or patients.

| Set | Enclosed white, < 5 grid cells | 5–49 grid cells | ≥ 50 grid cells | Share of enclosed white (small / mid / large) |
| --- | --- | --- | --- | --- |
| Development | −0.074 (−0.344 to +0.051) | −0.034 (−0.077 to +0.028) | +0.056 (+0.025 to +0.063) | 0.15 / 0.26 / 0.59 |
| Core needle biopsy | +0.284 (+0.078 to +0.476) | −0.202 (−0.307 to −0.076) | −0.102 (−0.164 to −0.045) | 0.35 / 0.37 / 0.28 |
| PANDA test | +0.105 (−0.008 to +0.217) | −0.165 (−0.222 to −0.108) | −0.028 (−0.058 to −0.0009) | 0.30 / 0.35 / 0.36 |

TABLE S4

Conditioning at scoring, development set, unshifted placement with the context margin. Glass ratio: flag rate of normal grid cells under patches more than half glass over that under patches with no glass, at 5% flagged normal tissue. Differences use the slide bootstrap of the development set (20,000 replicates), seed-pooled. The last row changes both the embedding and the adapters relative to the null embedding. Its difference from the mean embedding with adapters is +0.017 (0.005 to 0.038).

| Scoring | Partial area (seed 42 / 7) | Difference from null (95% CI) | Glass ratio (seed 42 / 7) |
| --- | --- | --- | --- |
| Null embedding | 0.871 / 0.879 | — | 9.8 / 10.1 |
| Mean UNI2-h embedding | 0.840 / 0.846 | −0.032 (−0.056 to −0.017) | 9.7 / 9.9 |
| Null, cross-attention key/value adapters off | 0.875 / 0.882 | +0.004 (0.001 to 0.009) | 9.8 / 10.0 |
| Null, all cross-attention adapters off | 0.874 / 0.876 | +0.0001 (−0.008 to +0.011) | 9.5 / 9.1 |
| Mean, all cross-attention adapters off | 0.858 / 0.863 | −0.014 (−0.031 to −0.0004) | 9.8 / 9.9 |